\documentclass[11pt,a4paper]{article}
\usepackage[T1]{fontenc}
\usepackage[utf8]{inputenc}
\usepackage{lmodern}
\usepackage[margin=1in]{geometry}
\usepackage{microtype,graphicx,array,longtable,authblk}
\usepackage[font=small,labelfont=bf]{caption}
\usepackage[numbers,sort&compress]{natbib}
\usepackage{url}
\usepackage[hidelinks]{hyperref}
\title{The wearable as part of the N-of-1 trial: measurement error, feedback and the role of agentic artificial intelligence}
\author[1,2,*]{Miguel Baidal}
\author[1]{Erik Derner}
\author[1]{Petr Kadera}
\affil[1]{Czech Institute of Informatics, Robotics and Cybernetics, Czech Technical University in Prague, Prague, Czechia}
\affil[2]{Faculty of Electrical Engineering, Czech Technical University in Prague, Prague, Czechia}
\affil[*]{Correspondence: \texttt{miguel.baidal@cvut.cz}}
\date{}

\begin{document}
\maketitle

\begin{abstract}
N-of-1 trials compare an intervention with a control in the same person, and wearable devices can support them by recording digital biomarkers, such as pulse rate variability, over long periods and outside the clinic. The wearable can easily be treated as a fixed ruler, whose measurement error is the same in every period and cancels out when the periods are compared. We argue that, in an N-of-1 trial, the wearable is part of what is being tested: its error can differ between people and change with the intervention and the measurement conditions, and the readings it shows can change the behavior of the person who sees them. Following the trial from its design to the reading of its result, we describe how the wearable can bias the estimated treatment effect, from changes in the measurement chain to feedback that changes the person, and what this requires of those who design such trials. We then discuss how agentic artificial intelligence (AI) could support this work alongside fixed rules for routine checks, by collecting context, deciding when to ask and reporting each reading with its uncertainty, within rules set before the trial, although it cannot establish whether the device measures correctly, and leaving decisions to humans. This argument has yet to be tested in real trials. Treating the wearable as part of the trial, and not as a fixed instrument outside it, can make wearable-based N-of-1 trials more trustworthy for personalized medicine.
\end{abstract}


\section{Introduction}
A treatment that works on average may not work for a specific person. A group result applies to an individual only when the process is the same in every person and stable over time, conditions unlikely to hold for human processes \cite{Molenaar_2004_ManifestoPsychologyIdiographic,Fisher_2018_LackGroupIndividual}; even in elite athletes, training adaptations must be understood through each athlete's own history \cite{Plews_2013_TrainingAdaptationHeart}. Patients react differently to the same treatment \cite{Schork_2015_PersonalizedMedicineTime,You_2022_N1Healthcare}. N-of-1 trials alternate treatment and control over time in the same patient to estimate that patient's response \cite{Schork_2015_PersonalizedMedicineTime}.

Wearable sensors and other digital health technologies provide dense personal data, which make it possible to study each person's own recurring health patterns \cite{Daza_2026_PrimerDigitalHealth}. Yet the signals are noisy and lack context, so they often fail to inform decisions \cite{Goodday_2026_HealthTrackersCompasses}.

In a wearable-based N-of-1 trial, the device can make different errors in each person, and the intervention may change these errors. There are therefore two distinct, potentially related sources of uncertainty: the person's underlying physiological state and how accurately the measurement system captures it (the device's error). This error may vary across individuals, physiological states, periods (the intervals in which the intervention or the control is given) and measurement conditions.
A trial does not need a clinical-grade device but one that is fit for purpose: validated for a defined population and context of use \cite{Goldsack_2020_VerificationAnalyticalValidation}, which United States guidance on trials asks for whether or not it is a medical device \cite{FDA_2023_DigitalHealthTechnologies}. Consumer devices are seldom validated for a trial's population and use (Section 2.1.2), and validation describes a group, not each participant. We address N-of-1 trials whose result guides what is done for that person, in clinical research and personalized care, including training; self-experimentation may accept a lower bar for the measurement, but faces the same threats. The reporting guideline for N-of-1 trials asks authors to describe the validity and reliability of the outcome tool \cite{Vohra_2015_CONSORTExtensionReporting}, but not whether these apply to the participant in the trial and across its periods and contexts. One recent study proposes person-specific baselines built from consumer wearable data to detect deviations from each person's usual pattern \cite{Hurwitz_2026_BeyondPopulationAverages}. Detecting a deviation, however, differs from estimating an intervention effect: the deviation may reflect a real change in the person's state, the intervention's effect, other life events or a change in how the device measures that state. We complement this work by asking whether measurement stays the same across intervention and control periods, and whether the readings themselves change the person who sees them.

Several examples come from endurance sport, a natural laboratory for how the body adapts to repeated stress \cite{Strahler_2026_BeyondFinishLine}: exercise activates the same hormonal and autonomic stress responses as psychosocial stressors, though to a different degree \cite{Skoluda_2015_IntraIndividualPsychological,Hermann_2019_PhysicalVersusPsychosocial}, and in athletes the training load is planned and recorded \cite{Bourdon_2017_MonitoringAthleteTraining}. Athletes thus illustrate the mechanisms without representing everyone.

In an N-of-1 trial, the wearable is part of what is being tested. Section 2 follows the resulting threats to validity through the trial (Figure 1, Table 1), and Section 3 discusses the role and limits of an artificial intelligence (AI) agent.

\begin{figure}[!t]
\centering
\includegraphics[width=\textwidth]{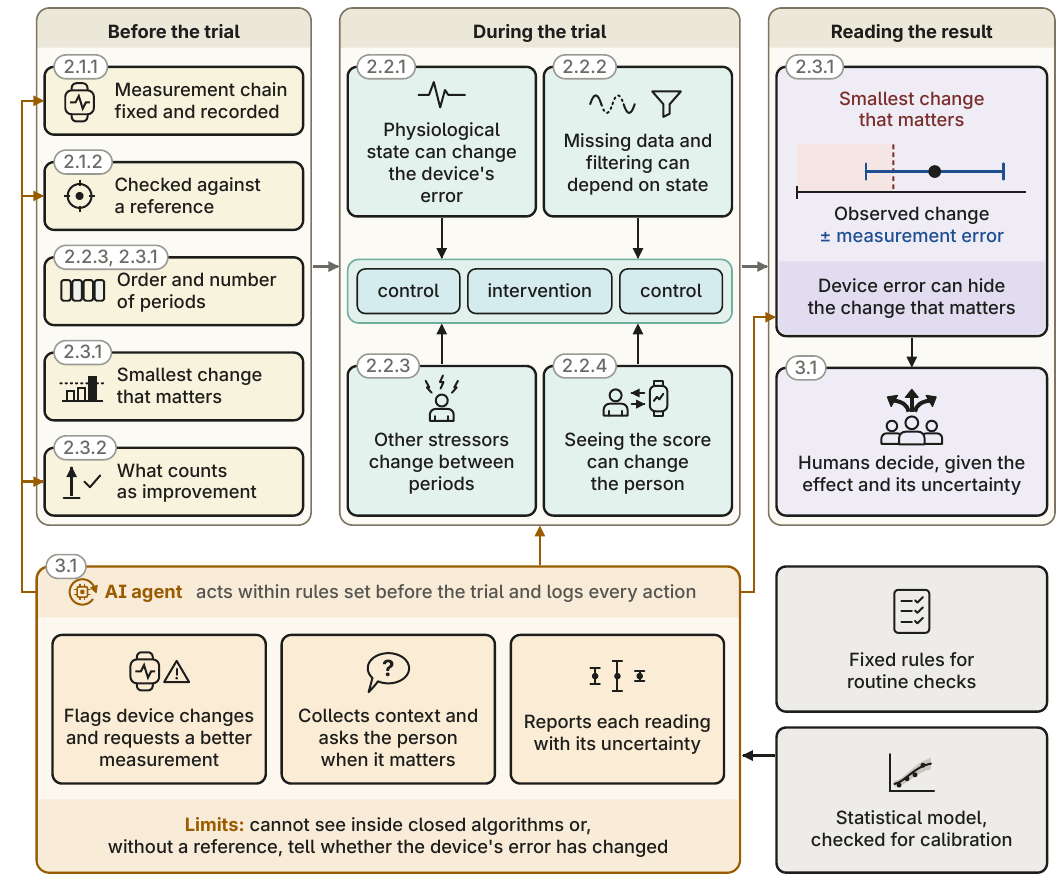}
\caption{How a wearable can bias the result of an N-of-1 trial, and how the protocol, supported by an AI agent, could limit that bias. The columns follow the trial from design to result (Section 2): what the protocol sets, where possible, before the trial; what can change during the control and intervention periods (one possible order shown); and how the result is read. In 2.3.1, an observed change with its measurement error (blue) is compared with the smallest change that matters (dashed red line; smaller changes shaded rose): here the error crosses that line, so whether the change matters remains unclear. An AI agent (amber) works within rules set before the trial, beside fixed rules for routine checks, and takes the uncertainty of each reading from a statistical model checked for calibration (Section 3.1); the decisions remain with humans. Amber arrows show where the agent acts; black arrows, what affects what; gray arrows, the order of the trial. Numbers refer to the sections of the text.}\label{fig:overview}
\end{figure}

\section{The wearable as part of the N-of-1 trial}
We focus on how the wearable as a measuring device can bias the estimate of an effect in one person; other threats are included where they interact with it. We follow the trial from its design to reading its result, although most challenges must be resolved before the first period.

\subsection{Before the trial}
\subsubsection*{2.1.1 The measurement chain can change without notice}
Although easily treated as a single, stable instrument, a wearable is a chain: a sensor captures a signal, an algorithm turns it into a metric \cite{Coravos_2019_DevelopingAdoptingSafe}, and device firmware can update automatically \cite{Woolley_2019_InvestigationWearableHealth}. Many such algorithms are proprietary, and some devices give only the processed output, not the raw signal \cite{Coravos_2019_DevelopingAdoptingSafe}, so researchers cannot see what an update changed; updates can be frequent, may affect the device's validation and are likely to be applied unnoticed mid-study \cite{Woolley_2019_InvestigationWearableHealth}. A firmware update between periods can therefore appear as a treatment effect. In the European Union, stand-alone medical device software needs a new device identifier whenever a change alters its performance, safety, intended use or data interpretation \cite[Annex VI, Part C, 6.5]{EU_2017_MDR}; consumer wearables that are not medical devices have no such obligation, although United States guidance asks trial sponsors to record the timing and nature of every update \cite{FDA_2023_DigitalHealthTechnologies}.

The device and its firmware, software and algorithm versions should be fixed where possible and recorded before the first period, and any change dated and handled in the analysis as a possible break in the series (Table 1).

\subsubsection*{2.1.2 Validation in a group may not hold for each participant}
Most validation studies of these sensors are small and include mostly healthy adults, while older people, people with obesity and people with darker skin are underrepresented \cite{Schipper_2026_RepresentationDifferentPopulations}, so a device validated in one group may not be valid for every participant; outside that range, the error is less well known. The error may depend on physical characteristics such as skin tone or body mass \cite{Schipper_2026_RepresentationDifferentPopulations}, and on the physiology being measured. For one wrist device, disagreement with the electrocardiogram (ECG) grew at higher vagal activity; the authors noted that it may be larger still in elite athletes, who have higher values but were not included \cite{CasanovaLizon_2026_PulseRR}.

Before the trial, the device should be checked, where feasible, against a reference in the participant's physiological range and in the trial's conditions (Table 1).

\subsection{During the trial}
\subsubsection*{2.2.1 Physiological state can change the device's error}
Comparing a person with themself seems to cancel the device's error, since the same device makes the same error in every period. This holds only for an error of the same size in every period, such as a constant offset; an error that grows or shrinks with the value measured, or that differs between periods because of the intervention or the conditions, does not cancel and becomes part of the apparent effect. A watch or ring with an optical sensor (photoplethysmography, PPG) does not measure the heartbeat; it detects the pulse arriving at the skin a little later, a delay called the pulse arrival time \cite{Ajtay_2023_OscillatingPulseArrival}. This delay combines the pre-ejection period (from the heart's electrical activation to the start of ejection) and the pulse's travel time through the arteries \cite{Payne_2006_PulseTransitTime,Ajtay_2023_OscillatingPulseArrival}. It changes with blood pressure, arterial stiffness and age \cite{Schafer_2013_AccuratePulseRate,Allen_2002_AgeRelatedChanges}, and when it changes from beat to beat, pulse rate variability (PRV) differs from heart rate variability (HRV) \cite{Ajtay_2023_OscillatingPulseArrival}. PRV can itself be a biomarker \cite{Yuda_2020_PulseRateVariability}, so the trial should state whether its outcome is PRV or HRV estimated from the pulse; only in the latter case is the difference an error. 

Agreement between PRV and HRV can also depend on the person's physiological state and profile. In a sleep-laboratory study, five of six wearable devices overestimated HRV at low values and underestimated it at high values \cite{Miller_2022_ValidationSixWearable}, so, if the same holds within a person, an intervention that raises HRV could look smaller than it is. Agreement with the ECG also tends to worsen with posture \cite{Schafer_2013_AccuratePulseRate,Lin_2026_AgingPosturalChanges}, physical activity and mental stress \cite{Schafer_2013_AccuratePulseRate} and varies more during exercise and stress tasks \cite{Xu_2026_AccuracyPhotoplethysmographyDerived}, so an intervention that changes these states could change the error between periods. Part of the apparent effect, or of its absence, would then be the device's error. Keeping the conditions fixed (time window, posture, side, body site and how the device is worn) reduces this risk, but only a simultaneous, time-synchronized reference, such as a chest-strap ECG, in each period can show whether the error has changed.

\subsubsection*{2.2.2 Missingness and filtering can depend on physiological state}
Wearable data can go missing because of the participant's state, so the gaps may fall in the periods that matter most \cite{Hurwitz_2026_BeyondPopulationAverages}. What filters discard may also be real physiology, and in elite athletes, stronger filter settings alone changed the HRV values \cite{Itaborahy_2024_KubiosThresholdBased}. Protocol guidelines, including the N-of-1 extension, ask how missing data will be prevented and handled statistically \cite{Chan_2013_SPIRIT2013Statement,Porcino_2020_SPIRITExtensionElaboration}, but not about gaps from an unworn device. Authors of mobile health trials most often found intervention integrity (implementing the intervention as intended) harder than in other trials \cite{LopezAlcalde_2024_MethodologicalChallengesRandomized}, and a gap from an unworn device must not be read as a missed intervention.

Each period should report what is missing and why, what was filtered and with which settings, and whether the intervention was done; the analysis should say how it handles state-dependent gaps (Table 1).

\subsubsection*{2.2.3 Other stressors change between periods}
Beyond the device, randomizing the order of periods and repeating them \cite{Vohra_2015_CONSORTExtensionReporting,Porcino_2020_SPIRITExtensionElaboration} reduce the risk that something else explains the result, but within one person they cannot guarantee that everything else is balanced. Other stressors, such as work, poor sleep, illness \cite{Altini_2021_BehindChangesResting} or psychological stress, can change between periods, and the person may also improve or decline over time regardless of the intervention \cite{Porcino_2020_SPIRITExtensionElaboration}. Part of the apparent effect may therefore come from them. Stressors may add up, a cumulative cost known as allostatic load \cite{McEwen_1993_StressIndividual}, so the same intervention could have a different effect depending on what else the person is going through. Even in sport, where the load can be estimated, the same session on different days can impose different internal loads depending on fatigue, emotional state, recent training or illness \cite{Bourdon_2017_MonitoringAthleteTraining}.

These stressors should be recorded or asked about in each period. Before the trial, it should also be decided whether each is adjusted for or is part of how the intervention works, as better sleep may be: adjusting for a factor that the intervention itself changes would remove part of its effect (Table 1).

\subsubsection*{2.2.4 Seeing the score can change the person}
The wearable is part of what is being tested in the most literal sense: the person sees its readings and may act on them, a form of measurement reactivity \cite{French_2021_ReducingBiasTrials}. Seeing the readings alone can change how a person feels: people with insomnia who were randomly given negative rather than positive sham sleep feedback reported worse daytime function \cite{Gavriloff_2018_ShamSleepFeedback}. This makes blinding harder than in a usual trial: the reporting guideline asks who was blinded to the intervention \cite{Vohra_2015_CONSORTExtensionReporting}, but a participant who sees their own readings could guess whether they are in an intervention or control period. The person may also become preoccupied with a sleep score (orthosomnia), which may reinforce anxiety about sleep \cite{Baron_2017_OrthosomniaPatientsTaking}. A score can influence the person's actions: if they train more or less after seeing it, the result reflects the intervention and the feedback together, unless the score is hidden in every period or the trial is designed to test that combination. Once the score becomes a target, it can stop being a good measure (Goodhart's law) \cite{Strathern_1997_ImprovingRatingsAudit}.

The trial should record whether the participant could see the score and what was shown, and hide the feedback \cite{French_2021_ReducingBiasTrials,FDA_2023_DigitalHealthTechnologies} or delay it where the intervention allows (Table 1).

\subsection{Reading the result}
\subsubsection*{2.3.1 Device error can hide the change that matters}
Any change in readings between intervention and control periods is tempting to take as the intervention's effect. Yet a change must be judged against two separate quantities \cite{Swinton_2018_StatisticalFrameworkInterpret}: the measurement error, from the instrument and from biological noise that leaves the true value unchanged, which determines whether the change stands out, and the smallest change that matters (smallest worthwhile change), which determines whether it is worth having. A change can be real but too small to matter, or large enough to matter but hidden by the error. The larger the random part of the device's error in that person, the longer the baseline and the more periods needed to see past it. Random error shrinks as readings are averaged, but consecutive readings are usually not independent \cite{Porcino_2020_SPIRITExtensionElaboration}, so they carry less information than their number suggests. In one simulation study, more frequent readings add power only up to a point, while more periods also protect against slow drifts. Which helps most depends on how readings vary over time \cite{Percha_2019_DesigningRobustN}. An error that changes with the intervention does not average out at all.

Usual N-of-1 design rules also apply: periods long enough for the effect to appear, with a washout or the first days excluded so that any carryover fades \cite{Chatters_2024_DevelopmentSetKey,Porcino_2020_SPIRITExtensionElaboration}, and repeated comparisons within the person, since a single comparison can be misled by chance and regression to the mean \cite{Atkinson_2015_TrueFalseInterindividual,Senn_2016_MasteringVariationVariance,Hecksteden_2015_IndividualResponseExercise}.

Before the trial, the protocol should fix the smallest change that matters, the number of periods needed given the measurement error, and how the readings will be summarized and analyzed \cite{Chan_2013_SPIRIT2013Statement,Porcino_2020_SPIRITExtensionElaboration} (Table 1). When several N-of-1 trials are combined, the analysis should include each individual's error; whether it remains stable within a person over time is not yet established \cite{Xu_2026_AccuracyPhotoplethysmographyDerived,CasanovaLizon_2026_PulseRR}.

\subsubsection*{2.3.2 Improvement has no single definition}
A real change is not necessarily an improvement: what counts as better depends on which outcome is chosen, on when it is measured and on what the person values. Health, for example, has no single measure: a person could feel better while their blood values worsen, or the opposite, and which counts more depends on the context. The trial could also measure resilience: how quickly and fully the person recovers after a stressor \cite{Scheffer_2018_QuantifyingResilienceHumans}.

What counts as improvement, the main outcome and its time span should be agreed before the trial, so that the outcome that happened to improve is not chosen afterwards (Table 1).

{\small\setlength{\tabcolsep}{4pt}
\begin{longtable}{|>{\raggedright\arraybackslash}p{0.18\textwidth}|>{\raggedright\arraybackslash}p{0.265\textwidth}|>{\raggedright\arraybackslash}p{0.265\textwidth}|>{\raggedright\arraybackslash}p{0.2\textwidth}|}
\caption{Challenges that the wearable poses at each step of an N-of-1 trial, the safeguards the protocol should set, the tasks an AI agent could support within those rules, and what the agent cannot establish or decide. Numbers refer to the points of Section 2.}\label{tab:challenges}\\
\hline
\textbf{Challenge} & \textbf{Protocol safeguards} & \textbf{Possible AI agent support} & \textbf{What the agent cannot establish or decide} \\ \hline
\endfirsthead
\hline
\textbf{Challenge} & \textbf{Protocol safeguards} & \textbf{Possible AI agent support} & \textbf{What the agent cannot establish or decide} \\ \hline
\endhead
\textbf{2.1.1 The measurement chain can change without notice} & Fix, where possible, and record the device, firmware, software and algorithm versions before the first period; date any change and, where feasible, overlap both versions & Logs the versions in every period, where the device reports them, checks that the clocks are synchronized and flags a possible break in the series & Changes inside closed algorithms that the manufacturer does not report \\ \hline
\textbf{2.1.2 Validation in a group may not hold for each participant} & Check the device, where feasible, against a reference in the participant's physiological range and in the conditions of the trial & Flags when the participant or the conditions fall outside those in which the device was validated & The device's error in that person, which needs a reference measurement \\ \hline
\textbf{2.2.1 Physiological state can change the device's error} & Keep the measurement conditions fixed; use a simultaneous, time-synchronized reference, such as a chest-strap ECG, in each period & Checks that the conditions stay fixed and schedules the reference checks the protocol sets in each period & Whether the error differs between periods, which the wearable's own signal alone cannot show \\ \hline
\textbf{2.2.2 Missingness and filtering can depend on physiological state} & Fix the filter settings before the trial; save the raw signal where possible; record non-wear apart from whether the intervention was done & Reports what is missing and why, marking the reason as unknown when it is, and what was filtered, and asks whether the intervention was done & Physiology that was never recorded or that a closed filter removed \\ \hline
\textbf{2.2.3 Other stressors change between periods} & Record or ask about other stressors in each period; decide before the trial whether each is adjusted for or part of how the intervention works & Gathers and labels context in whatever form the person prefers, such as voice or free text, and asks when it is missing & Its labels are interpretations of what the person reports; the role of each factor is a design decision \\ \hline
\textbf{2.2.4 Seeing the score can change the person} & Record whether the score was visible and what was shown; hide or delay feedback where the intervention allows it & Records what was shown and how often it was checked, and applies hidden or delayed feedback where the protocol sets it & How much seeing the score changed the estimated effect, which counting checks does not reveal \\ \hline
\textbf{2.3.1 Device error can hide the change that matters} & Fix the smallest change that matters, the number of periods, any extension rules and the analysis before the trial & Proposes, within those rules, when to ask for more periods or a better measurement & The effect and its uncertainty, which the statistical model estimates; the final decision on any extension \\ \hline
\textbf{2.3.2 Improvement has no single definition} & Define before the trial what counts as improvement, the main outcome and over what time span & Before the trial, helps make explicit what counts as improvement; after it, explains the result with its uncertainty & What counts as improvement \\ \hline
\end{longtable}}

\section{Discussion}
\subsection{What an AI agent can do, and what it should not}
A statistical model can estimate the effect and its uncertainty, but a trial also needs actions between data points: asking the person what happened, requesting a better measurement, or noticing that the firmware has changed. This work could be done by an AI agent, a system that analyzes the data and acts on it, on its own and within set rules (Table 1). Software already helps people design and run self-experiments \cite{Taylor_2018_QuantifyMe,Ishita_2026_CASEbot}; the role proposed here also covers whether the measurement can still be trusted. Routine checks can be left to fixed rules; the agent is useful in interpreting what the person reports in their own words, in deciding when it is worth asking and in choosing, among the procedures the protocol allows, the one that fits what has happened. Instead of a single number, each reading would come with a range, the context that may explain it and how far it can be trusted. On that basis, the agent would report the reading, request a better measurement or admit that it does not know, and ask the person only if the answer could change the decision. The agent can work only with what the device and the person make available: it cannot see inside closed algorithms, and without a reference measurement it cannot tell whether the device's error has changed.

Confidence in each reading should come from a statistical model, itself checked for calibration, not from the language model that generates the report, and the uncertainty about signal quality, measurement, prediction and cause should be reported separately. Language models tend to be overconfident when they state their confidence in words and to miss the limits of what they know \cite{Savage_2025_LargeLanguageModel,Griot_2025_LargeLanguageModels}, so explanations should rest on the recorded data, the statistical model's outputs and the agent's rules, not on the language model's account of its own reasoning. Prediction should be kept apart from decision: the agent can estimate what is likely to happen, but the decision should rest with humans. The agent's authority should therefore be set before the trial: it can run checks and ask questions on its own, but it should change the intervention or its allocation only within an adaptive design fixed in advance (Section 3.3), and every action should be logged. The agent's versions, like the device's, should be fixed and recorded, and its questions should follow the same rules in every period.

Before being trusted, a personal model or agent should outperform simple baselines suited to its task, such as the person's own moving average for a forecast, and more general models. It should be evaluated prospectively, on later data with its predictions sealed in advance, and show that it improves decisions before it influences them. For example, a language model given wearable sensor data predicted self-reported sleep disturbance and impairment no better than a logistic regression trained across participants on the same inputs \cite{Khasentino_2025_PersonalHealthLarge}.

\subsection{Limitations}
Comfort matters, since an unworn device records nothing, but comfort should not come at the expense of accuracy, and the device's cost can put it out of reach for some people.

The extra checks proposed here would also fall hardest on the people whom the device measures worst, such as those outside its validation groups (Section 2.1.2). In the European Union, data that reveal a person's physical or mental health are a special category of personal data, which may be processed only under conditions such as explicit consent \cite[Art. 4(15) and 9]{EU_2016_GDPR} and must be limited to what the trial needs \cite[Art. 5(1)(c)]{EU_2016_GDPR}, especially when an agent sends them to an external language model or shares them. This Perspective is conceptual: the threats and the role proposed for the agent are drawn from the literature and reasoning, and have yet to be tested in real N-of-1 trials.

\subsection{Toward adaptive N-of-1 trials}
A conventional N-of-1 trial usually fixes its periods in advance \cite{Porcino_2020_SPIRITExtensionElaboration} and gives its answer only at the end. A next step, so far tested in simulation, is a trial that learns as it goes: it can give more time to the intervention that is working better \cite{Pascual_2026_Platform1Bayesian}, or adjust the intervention using a model of how that person responds \cite{ElMistiri_2025_DataDrivenMobile}. The rules for these changes should be fixed before the trial, since giving one intervention more time leaves fewer periods of the other to compare it with, and if the intervention also changes the device's error, decisions based on those readings can amplify that error.

A longer-term direction is agentic AI for personalized monitoring in longitudinal clinical research.

\section{Conclusion}
When a wearable is used to compare a person with themself, its error cannot be assumed to cancel out: only an error of the same size in every period does, while one that changes with the value measured, the intervention or the conditions, or a reading that changes the person who sees it, can become part of the result. Trials should therefore fix the device, check its error in that person in every period and read the result against that error and the change that matters. An AI agent could support this work, within rules set before the trial, but the decisions would remain with humans.

\section*{Conflict of Interest}
The authors declare that the research was conducted in the absence of any commercial or financial relationships that could be construed as a potential conflict of interest.

\section*{Author Contributions}
MB: Conceptualization, Investigation, Methodology, Visualization, Writing -- original draft. ED: Supervision, Writing -- review \& editing. PK: Funding acquisition, Supervision, Writing -- review \& editing.

\section*{Funding}
This work was supported by the EU's Horizon Europe Programme under the Grant agreement Nr. 101314740 and by the European High-Performance Computing Joint Undertaking and the Ministry of Education, Youth and Sports of the Czech Republic within the Czech AI Factory (CZAI) project.

\section*{Generative AI Statement}
Generative AI was used to refine the wording of the text, to search for relevant citations and related work, and to refine the figure. The tool used was Claude (Anthropic, Claude Opus 5.5). The authors reviewed every output and checked each citation against its source.

\section*{Data Availability Statement}
No new data were created or analyzed in this study.

\bibliographystyle{unsrtnat}
\bibliography{references}

\end{document}